\documentclass{article}

\usepackage{arxiv}

\usepackage[utf8]{inputenc}   
\usepackage[T1]{fontenc}      
\usepackage{hyperref}         
\usepackage{url}              
\usepackage{booktabs}         
\usepackage{amsfonts}         
\usepackage{amsmath}          
\usepackage{nicefrac}         
\usepackage{microtype}        
\usepackage{graphicx}
\usepackage{xcolor}
\usepackage{listings}
\usepackage{caption}
\usepackage{multirow}
\usepackage{array}
\usepackage{enumitem}
\usepackage{natbib}
\usepackage{doi}              

\usepackage{tikz}
\usetikzlibrary{arrows.meta, positioning, fit, shapes.geometric, calc,
                backgrounds}
\DeclareRobustCommand{\hbF}{\tikz[baseline=-0.6ex]\fill[black!85] (0,0) circle (0.8ex);}
\DeclareRobustCommand{\hbH}{\tikz[baseline=-0.6ex]{\fill[black!85] (0,-0.8ex) arc[start angle=-90, end angle=90, radius=0.8ex] -- cycle;
  \draw[black!85, line width=0.45pt] (0,0) circle (0.8ex);}}
\DeclareRobustCommand{\hbN}{\tikz[baseline=-0.6ex]\draw[black!85, line width=0.45pt] (0,0) circle (0.8ex);}

\hypersetup{
  colorlinks = true,
  linkcolor  = blue!60!black,
  citecolor  = blue!60!black,
  urlcolor   = blue!60!black,
  pdfauthor  = {Laouen Belloli, Kenza Bennis, Giovanni Marraffini,
                Trinidad Borrell, Diego Fernandez Slezak, Jacobo Sitt},
  pdftitle   = {MEEGFlow: A Configuration-Driven Python Library
                for Reproducible M/EEG Preprocessing},
}

\definecolor{codebg}{HTML}{F7F7F7}
\definecolor{codeframe}{HTML}{CCCCCC}
\definecolor{kwcolor}{HTML}{0066CC}
\definecolor{strcolor}{HTML}{198754}
\definecolor{cmtcolor}{HTML}{6C757D}

\lstdefinestyle{pythonstyle}{
  backgroundcolor  = \color{codebg},
  frame            = single,
  rulecolor        = \color{codeframe},
  basicstyle       = \ttfamily\footnotesize,
  keywordstyle     = \color{kwcolor}\bfseries,
  stringstyle      = \color{strcolor},
  commentstyle     = \color{cmtcolor}\itshape,
  numbers          = left,
  numberstyle      = \tiny\color{cmtcolor},
  numbersep        = 6pt,
  breaklines       = true,
  keepspaces       = true,
  showstringspaces = false,
  tabsize          = 2,
  xleftmargin      = 1.5em,
  framexleftmargin = 1.5em,
  language         = Python,
  captionpos       = b,
}

\lstdefinelanguage{YAML}{
  keywords      = {true, false, null},
  keywordstyle  = \color{kwcolor}\bfseries,
  sensitive     = false,
  comment       = [l]{\#},
  commentstyle  = \color{cmtcolor}\itshape,
  stringstyle   = \color{strcolor},
  morestring    = [b]',
  morestring    = [b]"
}

\lstdefinestyle{yamlstyle}{
  backgroundcolor  = \color{codebg},
  frame            = single,
  rulecolor        = \color{codeframe},
  basicstyle       = \ttfamily\footnotesize,
  numbers          = left,
  numberstyle      = \tiny\color{cmtcolor},
  numbersep        = 6pt,
  breaklines       = true,
  showstringspaces = false,
  xleftmargin      = 1.5em,
  framexleftmargin = 1.5em,
  language         = YAML,
  captionpos       = b,
}

\lstdefinestyle{bashstyle}{
  backgroundcolor  = \color{codebg},
  frame            = single,
  rulecolor        = \color{codeframe},
  basicstyle       = \ttfamily\footnotesize,
  numbers          = none,
  breaklines       = true,
  showstringspaces = false,
  xleftmargin      = 1.5em,
  framexleftmargin = 1.5em,
  language         = bash,
  captionpos       = b,
}

\title{MEEGFlow: A Configuration-Driven Python Library\\
       for Reproducible M/EEG Preprocessing}

\author{
  Laouen Belloli\textsuperscript{1,2} \quad
  Kenza Bennis\textsuperscript{3} \quad
  Giovanni Marraffini\textsuperscript{1} \\[0.35em]
  \bfseries
  Trinidad Borrell\textsuperscript{1} \quad
  Diego Fernandez Slezak\textsuperscript{2} \quad
  Jacobo Sitt\textsuperscript{1} \\[0.8em]
  \textsuperscript{1}Institut du Cerveau, ICM, Inserm, CNRS, Sorbonne Université, Paris, France.\\
  \textsuperscript{2}Laboratorio de Inteligencia Artificial Aplicada, ICC, UBA, Argentina \\
  \textsuperscript{3}Sorbonne Université, Institut du Cerveau - Paris Brain Institute - ICM, Inserm,\\CNRS, APHP, Hôpital de la Pitié Salpêtrière, CENIR, Centre MEG-EEG, Paris, France \\[0.5em]
  \texttt{laouen.belloli@gmail.com}
}

\begin{document}
\maketitle


\begin{abstract}
The preprocessing of magnetoencephalography (MEG) and electroencephalography (EEG) data involves an ordered sequence of parameter-sensitive operations whose implementation can materially affect downstream results. Yet preprocessing choices are often reported at a level of detail insufficient for independent replication, and translating these choices into reproducible workflows can require substantial implementation and orchestration effort, particularly for large datasets. Although the MNE-Python and MNE-BIDS ecosystem provides a comprehensive and flexible framework for M/EEG analysis and standardized data organization, constructing, adapting, and deploying complete preprocessing workflows across datasets and computing environments generally requires additional workflow logic.

We present \textbf{MEEGFlow}, a configuration-driven framework built on MNE-Python and MNE-BIDS for defining, executing, extending, and documenting reproducible M/EEG preprocessing workflows. MEEGFlow separates the scientific definition of a workflow from data discovery and execution: the processing sequence is expressed as a plain-text YAML document specifying which steps are executed, in which order, and with which parameters, while the same workflow definition can be applied to different datasets and execution environments. EEG and MEG datasets can be discovered through a \texttt{BIDSReader} for Brain Imaging Data Structure (BIDS) datasets or through a \texttt{GlobReader} for arbitrary directory layouts described by glob patterns with named placeholders. A top-level \texttt{datatype} setting provides modality-specific EEG or MEG defaults, including channel selection and BIDS datatype discovery.

Twenty-five built-in steps cover common preprocessing operations, including filtering, resampling, bad-channel detection and interpolation, independent component analysis (ICA)-based artifact handling, standard MEG procedures such as Maxwell filtering, head-movement compensation and signal-space projection, event extraction, epoching, and the generation of interactive HTML and machine-readable JSON reports. The framework is extensible beyond these built-in operations: user-defined steps can be discovered automatically from a folder declared in the configuration, while a generic module interface allows functions and methods from installed Python packages to be incorporated into the workflow without requiring dedicated MEEGFlow wrappers. A shared per-recording context allows intermediate data representations to be retained and accessed across processing steps.

Recordings are processed independently, and the execution backend is configured separately from the scientific workflow. MEEGFlow supports sequential and local parallel execution and implements scheduler-based distributed backends for Slurm, PBS, SGE, LSF, and HTCondor through \texttt{dask-jobqueue}. By integrating workflow specification, heterogeneous data discovery, extensibility, execution, and structured provenance within a common configuration-driven framework, MEEGFlow aims to reduce the orchestration code required to construct and reproduce flexible M/EEG preprocessing pipelines. The open-source code is publicly available at \url{https://github.com/Picnic-DoC/meegflow}, allowing the community to contribute and extend it.

\end{abstract}


\section{Introduction}
\label{sec:intro}

Electroencephalography (EEG) and magnetoencephalography (MEG) provide non-invasive measures of neural activity at millisecond resolution and are central to cognitive neuroscience, clinical neurophysiology and brain-computer interface research \citep{Baillet2017,Cohen2017}. Before analysis, raw recordings typically undergo a sequence of preprocessing operations (filtering, re-referencing, artifact detection and rejection, event extraction and epoching) whose individual and cumulative effects on the signal can influence the conclusions drawn from the same data \citep{Delorme2004,Jas2017}.

This raises two related challenges. First, preprocessing is often under-reported: surveys of published event-related potential studies have shown that methods sections frequently describe preprocessing decisions at a level of detail insufficient for independent replication \citep{Clayson2019}. The OHBM COBIDAS MEEG recommendations have consequently specified the information required for transparent and reproducible reporting of M/EEG preprocessing \citep{Pernet2020}. Second, assembling a pipeline is a programming task: reproducing one may require reconstructing scripts, creating a barrier for researchers with limited programming experience and introducing variability between laboratories that believe they are doing the same thing \citep{Niso2022}.

A mature software ecosystem already provides the operations required for M/EEG preprocessing and analysis. EEGLAB \citep{Delorme2004}, FieldTrip \citep{Oostenveld2011} and Brainstorm \citep{Tadel2011} provide established MATLAB-based environments. MNE-Python \citep{Gramfort2013,Gramfort2014} is the corresponding Python library, and MNE-BIDS \citep{Appelhoff2019} connects it to the Brain Imaging Data Structure (BIDS) \citep{Gorgolewski2016,Pernet2019,Niso2018}, which standardizes the organization and description of subjects, sessions, tasks, acquisitions and runs. These environments expose rich collections of processing operations, but the complete specification of how those operations are assembled into a reproducible workflow generally remains encoded in scripts, batch definitions, graphical-interface histories, or an additional pipeline layer.

Several tools provide such a pipeline layer (Section~\ref{sec:related}), but they make different choices about where the structure of the workflow is represented. MNE-BIDS-Pipeline, for example, provides a comprehensive BIDS-native workflow in which configuration parameters control a predefined sequence of processing stages. osl-ephys takes a more flexible approach: its text or YAML configuration contains an ordered list of preprocessing functions, allowing steps to be omitted, reordered, repeated, and supplemented with user-defined functions. MEEGFlow builds on this declarative model while extending it across the surrounding workflow infrastructure. In MEEGFlow, the \texttt{pipeline:} field is an ordered list of named steps: steps may be omitted, reordered, or repeated with different parameters, and the list may include, alongside the built-in steps, custom steps written by the user and loaded from a folder named in the same document. The library therefore handles the infrastructure around the preprocessing sequence: file discovery, step dispatch, per-recording isolation, parallel execution, reporting, output placement and provenance recording.

The contributions of this paper are:
\begin{enumerate}[leftmargin=*, label=(\arabic*)]
  \item a description of a preprocessing library in which the executed sequence, and not merely its parameters, is a declarative data document that can be diffed, hashed, version-controlled and published alongside the data and/or the publication (Sections~\ref{sec:architecture} and~\ref{sec:steps});
  \item a configuration-driven mechanism for discovering and loading user-defined preprocessing steps in which user-written steps are loaded from a folder declared in the same configuration YAML file, so users can still extend the pipeline (Section~\ref{sec:custom}) without modifying MEEGFlow's internal code or explicitly registering them in the execution script;
  \item a reader abstraction that allows the same preprocessing configuration to be applied either to a BIDS-organized EEG or MEG dataset or to a legacy directory tree described by a glob pattern with named placeholders (Section~\ref{sec:readers});
  \item execution backends that treat one recording processed end to end as the unit of work, from a single process up to five high-performance computing (HPC) schedulers, selected through the \texttt{execution} block of the same configuration YAML file without requiring scheduler-specific submission code (Section~\ref{sec:execution});
  \item machine-readable JSON provenance and human-readable HTML reports generated from the record produced by each processing step, providing a structured account of preprocessing operations and parameters designed to facilitate reporting in line with the COBIDAS MEEG recommendations \citep{Pernet2020} (Section~\ref{sec:reports}).
\end{enumerate}

\section{Related Work}
\label{sec:related}

Existing M/EEG preprocessing tools differ on many axes (language, artifact strategy, quality metrics), but the axis that matters for this paper is \emph{what the configuration is allowed to determine}. On that axis the field falls into three families.

\subsection{Fixed sequences with tunable parameters}

In the largest family, the tool defines the sequence and the user supplies values for it.

\textbf{MNE-BIDS-Pipeline} \citep{Hochenberger2026}, whose methodological antecedent is the reproducible group study of \citet{Jas2018}, is the closest tool in the same ecosystem: Python, MNE-Python, MNE-BIDS, BIDS-native, HTML reporting, Dask-capable, and actively maintained. Its configuration is a Python module that the pipeline executes at load time, exposing a flat namespace of settings validated with a schema that reports misspellings. Those settings parameterize a step order that is a literal tuple in the source; the command line selects which stage or named step to run, but steps cannot be inserted, reordered or repeated. A BIDS root is mandatory and all reading goes through \texttt{read\_raw\_bids}, so non-BIDS data must be converted first.

\textbf{PyLossless} \citep{Huberty2026}, the Python successor to the MATLAB EEG-IP-Lossless pipeline \citep{Desjardins2021}, is configured by YAML, but that YAML is a nested parameter dictionary; the twelve-stage order is fixed in a method body. Its distinctive contribution is that the pipeline annotates rather than removes, deferring cleaning decisions to a separate rejection policy, and that it ships an interactive quality-control dashboard (the strongest human-in-the-loop review interface in this survey).

The MATLAB lineage sits in the same family: \textbf{HAPPE} \citep{GabardDurnam2018} is configured through an interactive questionnaire serialized to a binary parameter file; \textbf{MADE} \citep{Debnath2020} by toggle variables at the top of the pipeline script; \textbf{Automagic} \citep{Pedroni2019} through a graphical interface that also contributes objective quality metrics with user-set cut-offs; and \textbf{RELAX} \citep{Bailey2023} through a MATLAB configuration struct. Recent additions keep the same shape: \textbf{sEEGnal} \citep{RamirezTorano2026}, benchmarked against expert manual preprocessing; \textbf{EEG-Pype} \citep{Lodema2026}, wrapping MNE-Python behind a graphical interface; and \textbf{BIDSAlign} \citep{Zanola2024}, which merges heterogeneous repositories and handles both BIDS and non-BIDS input. Automagic’s developers state this design position explicitly in the project documentation (\url{https://github.com/methlabUZH/automagic/blob/502b2c4d0672ee4292f23eaf5665275d434886ca/README.md}), noting that they decided against offering a way to add plugins in order to keep the pipeline workflow under control. That is a defensible choice: fixing the sequence is how a tool guarantees that every user ran the analysis its authors validated.

\subsection{Declarative step sequences}

The second-largest family lets the configuration state the sequence. Among the M/EEG preprocessing tools considered here, two adopt this model.

\textbf{osl-ephys} \citep{vanEs2025}, part of the OHBA Software Library, is the closest tool to MEEGFlow in terms of pipeline specification. Like MEEGFlow, it is built in Python and on MNE-Python, and its text configuration defines an ordered sequence of preprocessing functions whose steps can be freely reordered and repeated. It also supports user-defined functions, Dask-based batch processing, per-recording logs, and subject- and summary-level HTML reports. The two tools therefore share the same general principle of representing the processing sequence declaratively rather than restricting users to a predefined order.

Their extensibility and execution models differ, however. In osl-ephys, configuration steps resolve to user functions, osl-ephys or MNE wrappers, or methods of MNE \texttt{Raw} and \texttt{Epochs} objects. Functions from other packages therefore require custom code, and custom functions must be passed as Python objects to the batch-processing functions; they are not accepted by the documented command-line entry point. Parallel execution similarly requires a Python driver script that instantiates a Dask client under a \texttt{\_\_main\_\_} guard, and no cluster-scheduler integration is documented. In MEEGFlow, by contrast, custom steps are discovered automatically from a folder declared in the configuration, while the generic \texttt{call\_module} step allows functions, classes, and object methods from installed Python packages to be invoked directly from the pipeline configuration. Execution is likewise selected through the \texttt{execution} block, without changing either the pipeline definition or the step code.

The two tools also differ in how they represent input data. osl-ephys is primarily file-centric: inputs are explicit file lists, optionally assembled using Python wildcard utilities, and each file is processed independently, so a recording split across several files, such as BIDS runs, is not combined; the documentation describes no BIDS input or output. MEEGFlow instead represents recordings through dataset entities. For BIDS datasets, recordings are discovered through MNE-BIDS \citep{Appelhoff2019} and can be selected by subject, session, task, acquisition, or run; the same entity-based model is extended to non-BIDS directory structures through glob patterns whose named placeholders become metadata entities. The distinction between the two frameworks therefore lies less in the declarative specification of preprocessing steps itself than in the infrastructure surrounding that specification: data discovery and grouping, integration of external operations, execution backends, and provenance. MEEGFlow is designed to keep these components under the same configuration-driven execution model, allowing the same scientific workflow to be applied across datasets and computing environments without requiring a separate orchestration script.

\subsection{Order written in user code or drawn in a GUI}

In the third family, the user sets the order, but in code or in a graphical interface rather than in a document the tool reads. In FieldTrip \citep{Oostenveld2011}, each function takes its own \texttt{cfg} structure and the pipeline is the MATLAB script that calls those functions in turn; in Brainstorm \citep{Tadel2011}, the order is drawn in a graphical pipeline editor, which can export it as a script. The sequence is therefore as free as in the declarative family, but its executable record is program code or an interface session rather than a configuration file.

\subsection{Algorithms and components}

Several widely used tools are components rather than pipelines and are complementary to all of the above. Autoreject \citep{Jas2017} cross-validates per-sensor peak-to-peak thresholds; PyPREP \citep{Appelhoff2022}, the Python implementation of the PREP pipeline \citep{BigdelyShamlo2015}, performs robust referencing and bad-channel detection; MNE-ICALabel \citep{Li2022} classifies independent component analysis (ICA) components. Each is an importable Python callable, and each can therefore be used from a MEEGFlow configuration through the \texttt{call\_module} step (Section~\ref{sec:steps}).

\subsection{Position of MEEGFlow}
\label{sec:position}

\begin{table}[htbp]
  \centering
  \caption{Features of MEEGFlow and representative MEG and EEG preprocessing tools (the notes below the table explain the symbols for each case).}
  \label{tab:comparison}
%

\setlength{\tabcolsep}{1pt}
\renewcommand{\arraystretch}{1.12}
\centering
\footnotesize

\newcommand{\mfrot}[1]{\rotatebox{90}{\parbox{2.55cm}{\raggedright #1}}}

\begin{tabular}{@{}>{\raggedright\arraybackslash}p{0.18\textwidth}
                >{\raggedright\arraybackslash}p{0.13\textwidth}
                >{\raggedright\arraybackslash}p{0.23\textwidth}
                *{7}{c}@{}}
\toprule
Tool & Language & Workflow specified as
  & \mfrot{Configuration-based pipeline}
  & \mfrot{Custom steps declared in the configuration}
  & \mfrot{BIDS compatible}
  & \mfrot{Non-BIDS input}
  & \mfrot{Parallel and HPC execution}
  & \mfrot{Quality-control report}
  & \mfrot{Graphical interface} \\

\midrule
\multicolumn{1}{@{}l}{\textit{Declarative step sequences}}\\
\textbf{MEEGFlow} & Python (MNE, MNE-BIDS) & YAML list of named steps with parameters
  & \hbF & \hbF & \hbF & \hbF & \hbF & \hbF & \hbN \\
osl-ephys & Python (MNE) & YAML list of named steps with parameters
  & \hbF & \hbH & \hbN & \hbF & \hbH & \hbF & \hbN \\
\addlinespace[2pt]
\multicolumn{1}{@{}l}{\textit{Fixed sequences with tunable parameters}}\\
MNE-BIDS-Pipeline & Python (MNE) & Python module of settings; order fixed in the source
  & \hbN & \hbN & \hbF & \hbN & \hbF & \hbF & \hbN \\
PyLossless & Python (MNE) & YAML parameter dictionary; order fixed in the code
  & \hbN & \hbH & \hbF & \hbH & \hbN & \hbF & \hbH \\
HAPPE v4 & MATLAB (EEGLAB) & Interactive prompts saved to a \texttt{.mat} file
  & \hbN & \hbN & \hbN & \hbH & \hbN & \hbH & \hbN \\
MADE & MATLAB (EEGLAB) & \texttt{0}/\texttt{1} toggles at the top of the script
  & \hbN & \hbN & \hbN & \hbH & \hbN & \hbH & \hbN \\
Automagic & MATLAB (EEGLAB) & GUI project and configuration sections
  & \hbN & \hbN & \hbF & \hbF & \hbN & \hbF & \hbF \\
RELAX & MATLAB (EEGLAB) & GUI, or a \texttt{RELAX\_cfg} struct in a script
  & \hbN & \hbN & \hbF & \hbH & \hbN & \hbH & \hbF \\
\addlinespace[2pt]
\multicolumn{1}{@{}l}{\textit{Order written in user code, or drawn in a GUI}}\\
FieldTrip & MATLAB & Per-function \texttt{cfg} structs in a script
  & \hbN & \hbH & \hbH & \hbF & \hbF & \hbN & \hbN \\
Brainstorm & MATLAB & GUI pipeline editor, exportable as a script
  & \hbN & \hbH & \hbF & \hbF & \hbH & \hbF & \hbF \\
\bottomrule
\end{tabular}

\vspace{4pt}
{\raggedright\scriptsize
\hbF\ full support; \hbH\ partial; \hbN\ none.
\textit{Custom steps}: \hbH\ possible only through code, not possible from the config.
\textit{BIDS compatible}: \hbH\ partial support (FieldTrip).
\textit{Non-BIDS input}: \hbH\ a flat folder of fixed formats, one assumed format, or the Python API only.
\textit{Parallel and HPC execution}: \hbH\ limited.
\textit{Quality-control report}: \hbF\ a report on the data (HTML, dashboard or GUI); \hbH\ tables of metrics, or workflow provenance only.
\textit{Graphical interface}: \hbH\ a quality-control dashboard only. \par}
\end{table}

Table~\ref{tab:comparison} summarizes the comparison. Taking the three families together, MEEGFlow occupies a specific position in the M/EEG tooling landscape. Its YAML document specifies the processing sequence itself: which steps run, in what order, how often and with what parameters, including custom steps loaded from a folder named in that same document. It is the only pipeline we are aware of in which such a document also runs unchanged on either a BIDS dataset or an arbitrary directory layout described by a glob pattern. Also, as far as we are aware, it is the only tool in Table~\ref{tab:comparison} in which the document that defines the step sequence also selects sequential, local parallel or HPC-scheduler execution, so moving a pipeline between these settings requires no programming.

This position is a deliberate trade-off. It gives users from adjacent fields a ready-to-use pipeline whose configuration file is also its reproducibility record, which can be moved to an HPC cluster by editing the \texttt{execution} block, and which can be extended with new steps, or with functions from packages outside the built-in steps, with little or no coding. The cost is that custom steps are checked only for their name and number of parameters (Section~\ref{sec:custom}).

\section{Software Architecture}
\label{sec:architecture}

\subsection{Execution flow}
\label{sec:flow}

\begin{figure}[tbp]
  \centering

\definecolor{mfcfgfill}{HTML}{EEF0FA}
\definecolor{mfcfgdraw}{HTML}{3F4A9A}
\definecolor{mfdatfill}{HTML}{EDF6EF}
\definecolor{mfdatdraw}{HTML}{2F6E45}
\definecolor{mfframefill}{HTML}{F7F7F9}
\definecolor{mfframedraw}{HTML}{BFC1CC}
\definecolor{mfsub}{HTML}{4F5462}

\providecommand{\mfb}[2]{{\footnotesize\bfseries #1}\\[1pt]{\scriptsize\color{mfsub}#2}}

\begin{tikzpicture}[
  box/.style   = {rounded corners=2pt, line width=0.5pt, align=center,
                  inner sep=3pt, minimum height=0.95cm},
  cfg/.style   = {box, draw=mfcfgdraw, fill=mfcfgfill},
  dat/.style   = {box, draw=mfdatdraw, fill=mfdatfill},
  cfgw/.style  = {box, draw=mfcfgdraw, fill=white},
  datw/.style  = {box, draw=mfdatdraw, fill=white},
  opt/.style   = {box, draw=mfcfgdraw, fill=white, dashed},
  sub/.style   = {box, draw=mfcfgdraw, fill=white, minimum height=0.8cm},
  frame/.style = {rounded corners=3pt, draw=mfframedraw, fill=mfframefill,
                  line width=0.4pt},
  ac/.style    = {-{Latex[length=1.6mm,width=1.2mm]}, draw=mfcfgdraw, line width=0.6pt},
  ad/.style    = {-{Latex[length=1.6mm,width=1.2mm]}, draw=mfdatdraw, line width=0.6pt},
  layer/.style = {circle, fill=mfcfgdraw, text=white, font=\scriptsize\bfseries,
                  inner sep=0pt, minimum size=4.4mm},
  note/.style  = {font=\scriptsize, text=mfsub, align=center},
]
\def\cw{4.7cm}

\node[cfg, text width=\cw, minimum height=1.4cm] (yaml)   at (3.15,0)
  {\mfb{YAML configuration}{\texttt{pipeline:} steps and parameters\\ \texttt{datatype:} eeg or meg\\ \texttt{execution:} backend\\ \texttt{custom\_steps\_folder:} path to custom functions}};
\node[opt, text width=\cw] (custom) at (8.45,0)
  {\mfb{Custom steps (optional)}{\texttt{custom\_steps\_folder/*.py}}};
\node[dat, text width=\cw] (data)   at (13.75,0)
  {\mfb{Data files}{a BIDS dataset or any directory tree}};

\node[cfgw, text width=\cw] (cload) at (3.15,-2.05)
  {\mfb{Configuration loader}{YAML parsed into a dictionary}};
\node[cfgw, text width=\cw] (sload) at (8.45,-2.05)
  {\mfb{Step loader}{imports every public two-argument function}};
\node[datw, text width=\cw] (reader) at (13.75,-2.05)
  {\mfb{File reader}{\texttt{BIDSReader} (MNE-BIDS) or \texttt{GlobReader}}};

\node[cfg, text width=10.0cm] (reg) at (5.8,-3.6)
  {\mfb{Step registry: name $\mapsto$ function}{25 built-in steps plus the custom ones; a custom step replaces a built-in step of
   the same name. Step names, the custom-steps folder and the backend are checked before any data are read.}};
\node[dat, text width=\cw] (rlist) at (13.75,-3.6)
  {\mfb{Recording list}{file paths and metadata, one entry per recording}};

\node[cfg, text width=15.3cm] (jobs) at (8.45,-5.15)
  {\mfb{Job manager: \texttt{MEEGFlowPipeline}}{builds one job per recording and passes it to the execution layer; it never handles M/EEG data itself}};

\node[frame, minimum width=15.5cm, minimum height=2.0cm] (exec) at (8.45,-7.05) {};
\node[font=\footnotesize\bfseries, anchor=north] at (exec.north)
  {\rule{0pt}{2.6ex}Execution layer {\normalfont\scriptsize\color{mfsub}(backend set by \texttt{execution: backend})}};
\node[sub, text width=4.3cm] (seq) at (3.15,-7.35)
  {\mfb{\texttt{sequential}}{the default, in a single process}};
\node[sub, text width=4.3cm] (loc) at (8.45,-7.35)
  {\mfb{\texttt{local}}{Dask \texttt{LocalCluster} on one machine}};
\node[sub, text width=4.3cm] (hpc) at (13.75,-7.35)
  {\mfb{\texttt{dask-jobqueue}}{\texttt{slurm} $\cdot$ \texttt{pbs} $\cdot$ \texttt{sge} $\cdot$ \texttt{lsf} $\cdot$ \texttt{htcondor}}};

\node[note, font=\scriptsize\itshape] (unit) at (8.45,-8.45)
  {one job per recording: read, run every step, save, report};

\node[frame, minimum width=15.5cm, minimum height=2.15cm] (recs) at (8.45,-9.95) {};
\node[cfgw, text width=4.3cm, minimum height=0.8cm] (r1) at (3.15,-9.5)
  {\mfb{Recording 1}{full pipeline on its own context}};
\node[cfgw, text width=4.3cm, minimum height=0.8cm] (r2) at (8.45,-9.5)
  {\mfb{Recording 2}{full pipeline on its own context}};
\node[font=\footnotesize] at (11.1,-9.5) {\dots};
\node[cfgw, text width=4.3cm, minimum height=0.8cm] (rn) at (13.75,-9.5)
  {\mfb{Recording $N$}{full pipeline on its own context}};
\node[note, text width=15.1cm] at (8.45,-10.5)
  {Each job runs the ordered steps as \texttt{f(context, step\_config)} on a \texttt{PipelineContext}: the recording's entries
   (\texttt{raw}, \texttt{epochs}, \texttt{ica}, \dots) plus reader, configuration and output-path services.
   A recording that raises is recorded as \texttt{\{"error": str(exc)\}}, and the batch continues.};

\node[dat, text width=\cw] (o1) at (3.15,-11.85)
  {\mfb{Preprocessed files}{raw or epochs as FIF, pickle, HDF5 or NumPy}};
\node[dat, text width=\cw] (o2) at (8.45,-11.85)
  {\mfb{JSON and HTML reports}{per-step provenance and an interactive \texttt{mne.Report}}};
\node[dat, text width=\cw] (o3) at (13.75,-11.85)
  {\mfb{Batch summary}{\texttt{pipeline\_results.json}: subject $\mapsto$ per-recording results or errors}};
\node[note, text width=15.1cm] at (8.45,-13.0)
  {Files and reports go under the derivatives root (by default \texttt{<dataset\_root>/derivatives/meegflow});
   the batch summary always goes under \texttt{<dataset\_root>/derivatives/meegflow}.};

\foreach \n/\y in {1/0, 2/-2.05, 3/-3.6, 4/-5.15, 5/-7.05, 6/-9.95, 7/-11.85}
  \node[layer] at (0.2,\y) {\n};
\node[font=\scriptsize\bfseries, text=mfcfgdraw] at (0.2,0.75) {Layer};

\draw[ac] (yaml)   -- (cload);
\draw[ac, dashed] (custom) -- (sload);
\draw[ad] (data)   -- (reader);
\draw[ac] (cload.south) -- (cload.south |- reg.north);
\draw[ac] (sload.south) -- (sload.south |- reg.north);
\draw[ad] (reader) -- (rlist);
\draw[ac] (reg.south |- reg.south) ++(0,0) -- (reg.south |- jobs.north);
\draw[ad] (rlist.south) -- (rlist.south |- jobs.north);
\draw[ac] (jobs.south) -- (exec.north);
\draw[ac] (exec.south) -- (unit.north);
\draw[ac] (unit.south) -- (recs.north);
\foreach \o/\x in {o1/3.15, o2/8.45, o3/13.75}
  \draw[ad] (\x, -11.025) -- (\o.north);

\node[cfg, minimum height=0.3cm, minimum width=0.55cm, inner sep=0pt] (lg1) at (4.3,-13.65) {};
\node[font=\scriptsize, anchor=west] at (lg1.east) {configuration and control};
\node[dat, minimum height=0.3cm, minimum width=0.55cm, inner sep=0pt] (lg2) at (8.0,-13.65) {};
\node[font=\scriptsize, anchor=west] at (lg2.east) {data path};
\node[opt, minimum height=0.3cm, minimum width=0.55cm, inner sep=0pt] (lg3) at (10.4,-13.65) {};
\node[font=\scriptsize, anchor=west] at (lg3.east) {optional};
\end{tikzpicture}
  \caption{Architecture of a MEEGFlow run, in the seven layers referred to in the text, numbered on the left: (1) the three inputs; (2) the components that load them; (3) the step registry and the recording list they produce; (4) the job manager, which creates one job per recording; (5) the execution layer, with the backend selected in the configuration; (6) the jobs, each running the ordered steps on its own \texttt{PipelineContext}; and (7) the outputs. Blue boxes carry configuration and control, green boxes the data path, and the dashed box is optional.}
  \label{fig:architecture}
\end{figure}
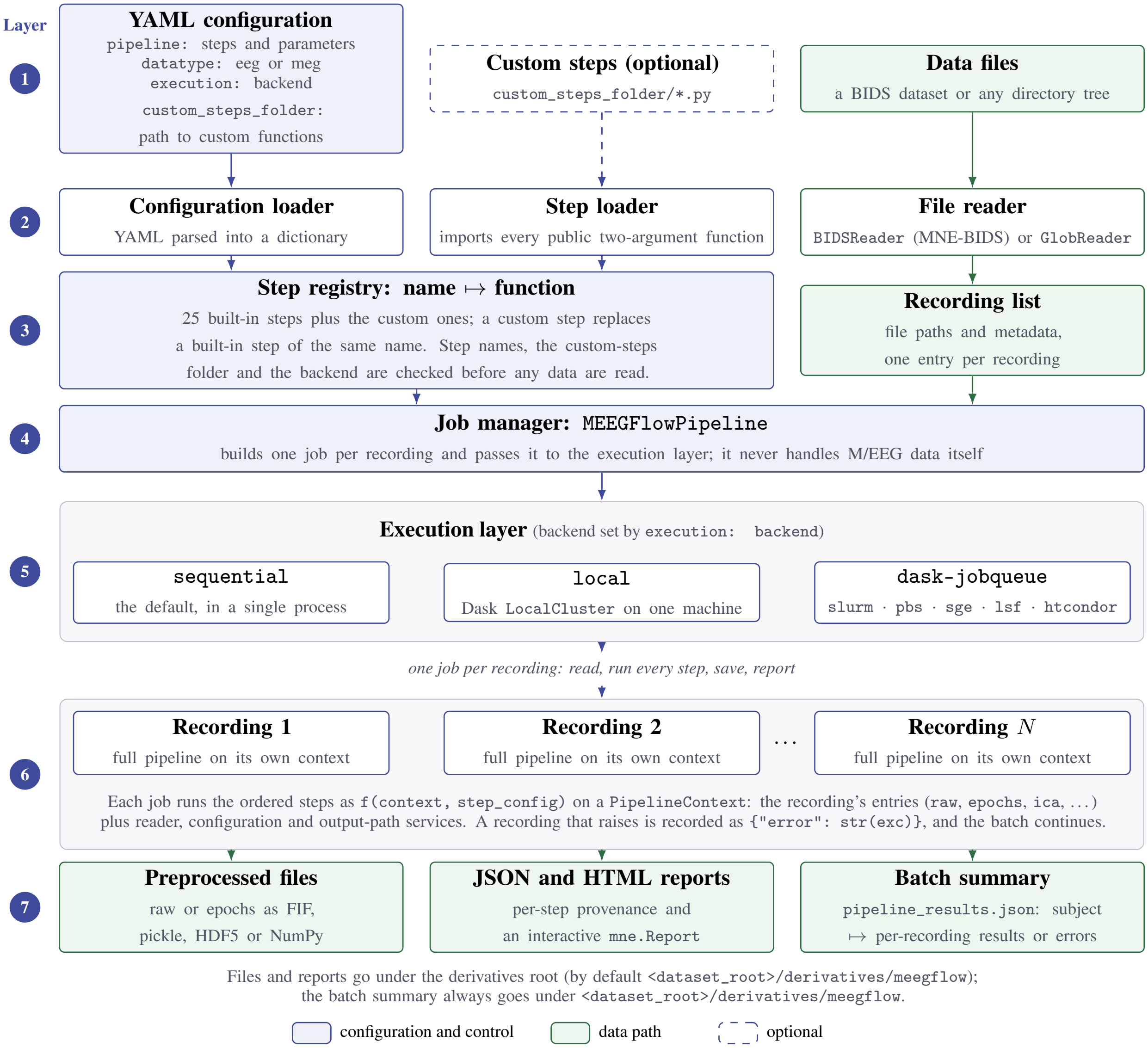

A MEEGFlow run is defined by three inputs (Figure~\ref{fig:architecture}, layer 1): a YAML configuration file, an optional folder of custom Python steps, and the dataset itself. The dataset can be a BIDS dataset or any directory tree described by a glob pattern. The configuration lists the processing steps in order, with their parameters and, optionally, the execution backend (Section~\ref{sec:config}). It does not select the input recordings, so the same pipeline can be applied unchanged to any dataset.

Each input is handled by its own component (Figure~\ref{fig:architecture}, layer 2). The configuration is parsed from YAML into a dictionary. The step loader imports the custom steps from the custom-steps folder by looking for every public function with the two-argument step signature (Section~\ref{sec:custom}). The file reader, built on MNE-BIDS \citep{Appelhoff2019} for BIDS datasets or on pattern matching for other directory trees, queries the dataset using user-supplied filters on subject, session, task, acquisition and run (Section~\ref{sec:readers}).

These components produce two structures (Figure~\ref{fig:architecture}, layer 3). Built-in and custom steps are merged into a step registry that maps each step name to its implementation. A custom step replaces any built-in step with the same name, so users can change default behavior without modifying the library. Every step named in the configuration is checked against the registry before any data are processed, so a misspelled step name is reported immediately rather than partway through a batch. Meanwhile, the reader produces the recording list, where each entry holds the file paths of one recording together with its metadata.

The job manager (Figure~\ref{fig:architecture}, layer 4) pairs the pipeline with each entry in the recording list, creating one self-contained job per recording, and passes these jobs to the execution layer. It never handles the M/EEG data itself, which keeps job management separate from signal processing.

The execution layer (Figure~\ref{fig:architecture}, layer 5) chooses the backend specified in the configuration (Section~\ref{sec:execution}). By default, jobs run one after another in a single process. For local parallel execution, MEEGFlow uses Dask to spread jobs across the cores of one workstation. To run jobs on HPC clusters through their batch schedulers (Slurm, PBS, SGE, LSF and HTCondor), MEEGFlow uses \texttt{dask-jobqueue}. Switching backends requires editing only the \texttt{execution} block of the configuration (and installing the optional dependencies of the chosen backend); neither the pipeline definition nor the step code changes.

Each job loads its recording and runs the configured steps in order (Figure~\ref{fig:architecture}, layer 6). Steps share state through a per-recording \texttt{PipelineContext} (Section~\ref{sec:context}): a dictionary-like container holding the intermediate data objects (e.g.\ continuous data, events, epochs, ICA solutions) and services common to all steps, such as channel selection and output-path resolution. Each recording has its own context, and no data object passes between jobs, so recordings can be processed in parallel. MEEGFlow parallelizes across recordings rather than within a single recording. If an exception is raised while processing one recording, it is caught and recorded as that recording's error, and the remaining jobs continue.

Outputs (Figure~\ref{fig:architecture}, layer 7) are produced by dedicated steps included in the pipeline (Section~\ref{sec:reports}). The save step writes preprocessed continuous or epoched data in FIF, HDF5, NumPy or pickle format. The report steps generate a JSON report of each step's parameters and outcome, and an interactive HTML report built on \texttt{mne.Report} \citep{Gramfort2013}. These files are written with BIDS-style filenames under a derivatives directory, by default \texttt{<dataset\_root>/derivatives/meegflow}. When all jobs have finished, the \texttt{meegflow} command-line interface collects their results, including any errors, into a single batch summary file, \texttt{pipeline\_results.json}, which is always written under \texttt{<dataset\_root>/derivatives/meegflow}, even when another output root is given.

\subsection{The configuration document}
\label{sec:config}

A MEEGFlow configuration is a YAML document with four recognized top-level keys. \texttt{pipeline} is an ordered list of mappings, each with a required \texttt{name} key naming a step and any number of sibling keys that become that step's parameters. \texttt{custom\_steps\_folder} names the folder of custom steps (Section~\ref{sec:custom}). \texttt{execution} selects the backend (Section~\ref{sec:execution}). \texttt{datatype} declares whether the pipeline processes EEG (the default) or MEG, and selects the defaults that steps use when a parameter is omitted. With \texttt{datatype: meg}, steps pick the MEG channels (magnetometers and gradiometers, without the reference channels) instead of the EEG channels; the BIDS reader searches the \texttt{meg} datatype; and outputs are labeled \texttt{meg}. A parameter given in a step always takes precedence. Without the key, steps select the EEG channels, the BIDS reader detects the datatype, and outputs are labeled with the datatype of the data. Every other top-level key is ignored by the library, though a custom step can read one, because the whole configuration is reachable from the context.

\begin{figure}[tbp]
  \centering
  \includegraphics[width=\linewidth]{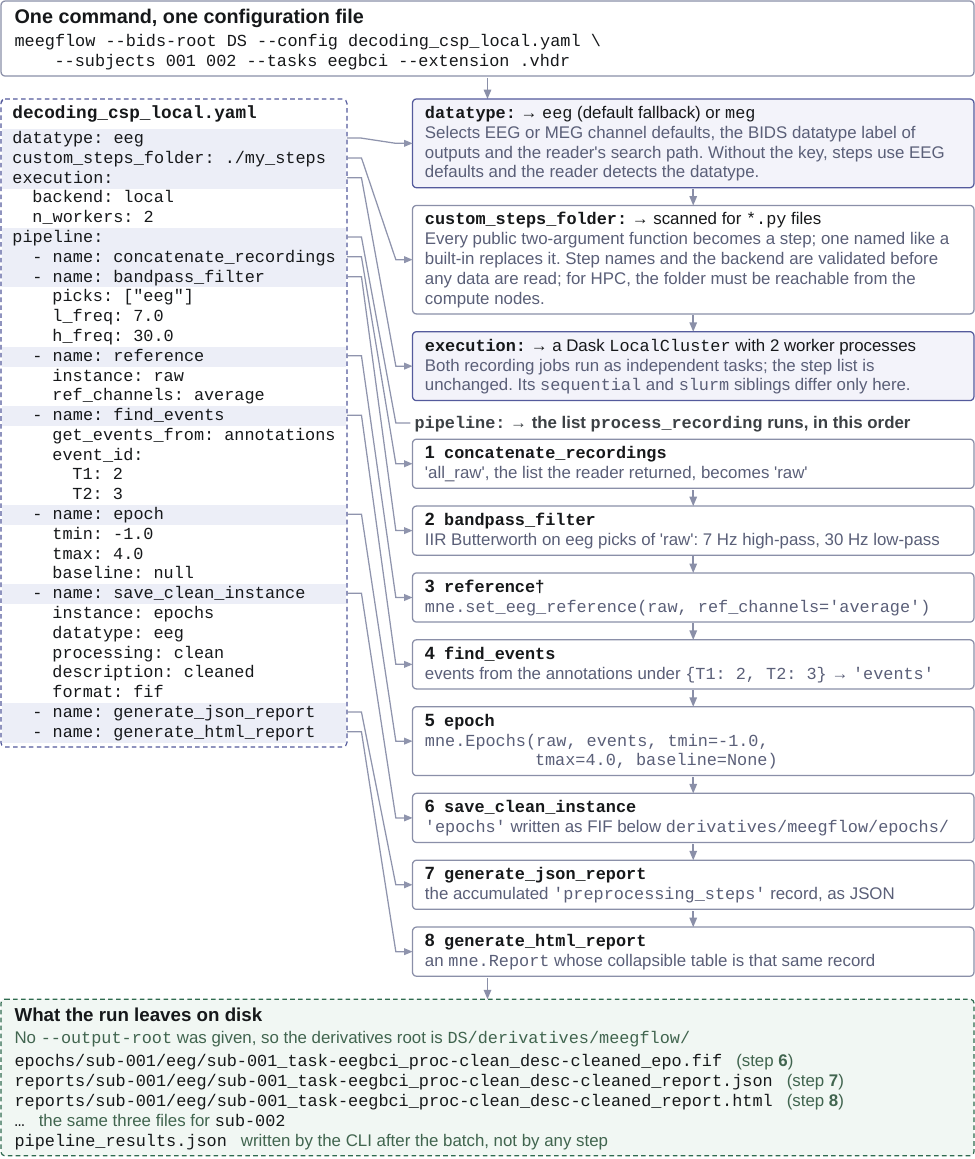}
  \caption{From configuration to execution. The configuration shown is
    \texttt{decoding\_csp\_local.yaml}, a test fixture of the MEEGFlow
    repository, with the \texttt{datatype} and \texttt{custom\_steps\_folder}
    keys added for illustration. Step names and the custom-steps folder are checked when the
    pipeline is constructed, and the execution backend when the run starts,
    both before any data are read. The \texttt{pipeline} list then runs in
    order for each recording, with each step's sibling keys passed as its
    parameters. $^{\dagger}$At the version described here, \texttt{reference}
    leaves \texttt{raw} unchanged (Table~\ref{tab:steps}).}
  \label{fig:config}
\end{figure}

Three properties of the pipeline list follow directly from its being a list. Steps may be omitted; steps may be reordered; and the same step may appear more than once with different parameters. The last is useful in practice: for example, saving both the continuous and the epoched data is done by repeating \texttt{save\_clean\_instance} with different parameters. Figure~\ref{fig:config} traces one such document from parsing to execution.

\subsection{Custom steps}
\label{sec:custom}

Custom steps are loaded from the folder named by \texttt{custom\_steps\_folder}. Every \texttt{*.py} file in that folder whose name does not begin with an underscore is imported, and from each module the loader registers every function in the module's namespace, including functions the module imports, whose name does not begin with an underscore and that takes exactly two parameters. A file that raises on import is logged and skipped, and the run continues; a missing or non-directory path raises an error before any recording is processed. By scanning a folder named in the configuration instead of using a plugin system, as other libraries do, we let users add custom steps without writing any registration code.

It is important to note that the loader checks only a custom step's name and number of parameters, and that custom steps are not covered by the library's test suite, so a custom step that is not properly coded can introduce errors into the pipeline. This is the cost of loading any two-argument function as a step without registration, which is what lets users add a step by writing a single function.

\subsection{Readers}
\label{sec:readers}

A reader turns entity filters into a list of recordings, each of which is a list of file paths plus the metadata extracted from them. Two implementations ship.

\paragraph{BIDSReader.}
For datasets following the BIDS specification \citep{Gorgolewski2016,Pernet2019}, the reader delegates entity discovery to MNE-BIDS \citep{Appelhoff2019}. Unspecified entities are resolved by querying the dataset, specified ones are taken as given, and the Cartesian product of subject, session, task and acquisition is matched against the dataset; runs are filtered afterwards. All files matching one (subject, session, task, acquisition) combination form a \emph{single} recording, so multiple runs arrive together in one job and must be joined by an explicit \texttt{concatenate\_recordings} step rather than implicitly. When subjects or sessions are given, MNE-BIDS include patterns restrict the search for the remaining entities to their folders, so the rest of the dataset is not scanned. The reader searches one BIDS datatype (\texttt{eeg}, \texttt{meg}, \texttt{ieeg} or \texttt{nirs}). It is taken from the \texttt{-{}-datatype} command-line option, which takes precedence, or from the configuration's \texttt{datatype} key (\texttt{eeg} or \texttt{meg}); otherwise it is detected in the dataset, which selects EEG when present and raises an error when several other datatypes are. The command-line option changes only what the reader searches, while the step defaults follow the configuration key. When no \texttt{-{}-extension} is given, the command-line interface searches for \texttt{.fif} files if the datatype is set to \texttt{meg} (by the option or the key) and for BrainVision \texttt{.vhdr} files otherwise, so an MEG dataset whose datatype is only detected needs \texttt{-{}-extension .fif}.

\paragraph{GlobReader.}
For datasets that predate BIDS or cannot be structured as BIDS, a glob pattern with named placeholders such as \texttt{participants/\{subject\}/rec/\{task\}.mff} is parsed three ways when the reader is constructed: into the list of variable names, into a glob pattern for file-system matching, and into a regular expression in which the first occurrence of each placeholder becomes a named capture group and each repeat becomes a back-reference. Metadata are extracted from a path only when its repeated placeholders agree; a path that matches the glob pattern but not the regular expression is still processed, without metadata, and all such paths are grouped into a single recording that passes every entity filter. Variables whose names coincide with BIDS entities participate in filtering; others are extracted as metadata. Grouping follows from the pattern: files are grouped by the full tuple of extracted variables, so a named placeholder splits recordings apart while a bare \texttt{*} folds them together into one recording. Within a group, the matches are not sorted, so a recording made of several files is concatenated in the order in which the file system returns them.

\subsection{Execution backends}
\label{sec:execution}

The unit of work is one recording processed end to end: read, run every configured step, save, report. Within a recording, the steps run one after another, and any parallelism below the recording level is implemented inside each step (for example, the \texttt{n\_jobs} parameter of \texttt{bandpass\_filter} parallelizes filtering over the cores).

The \texttt{execution} block of the configuration file specifies where parallelization happens and how:

With \texttt{sequential}, the default, the launching command processes every recording itself: one at a time, in order, in the same process, with a progress bar in the terminal from which it was started. It needs no optional dependency.

With \texttt{local}, the run is still launched and completed by a single command on a single machine, but recordings are processed in parallel. The launching process starts a Dask \texttt{LocalCluster} with \texttt{n\_workers} workers, which by Dask's default are separate processes on the same machine, submits one task per recording, and collects each result as it finishes. A worker runs as many recordings at once as it has threads. Unless \texttt{threads\_per\_worker} is set in the block's \texttt{cluster\_kwargs} mapping, which MEEGFlow passes unchanged to \texttt{LocalCluster}, Dask gives each worker $\lceil c/n \rceil$ threads on a machine with $c$ cores and $n$ = \texttt{n\_workers}, so the number of recordings processed, and held in memory, at once follows the core count rather than \texttt{n\_workers}.

With \texttt{slurm}, \texttt{pbs}, \texttt{sge}, \texttt{lsf} or \texttt{htcondor}, recordings are spread across the nodes of an HPC cluster through \texttt{dask-jobqueue}. The run is launched once, from a node of the cluster that can submit jobs to its batch scheduler. The launching process builds the matching \texttt{dask-jobqueue} cluster, which runs the Dask scheduler inside that same process. For these backends, \texttt{n\_workers} specifies the number of batch jobs to request in parallel from the cluster, instead of the number of worker processes, and scheduler settings such as the queue and the cores, memory and walltime of each batch job go in \texttt{cluster\_kwargs}, which is passed unchanged to the \texttt{dask-jobqueue} cluster. Each batch job, once the batch scheduler starts it on a compute node, runs Dask workers that connect back to the launching process and receive recordings from it, so recordings are processed in parallel on as many compute nodes as the batch scheduler allocates. The launching command blocks until the last recording has returned, and the node it runs on must stay up and reachable from the compute nodes for the whole run.

\subsection{The pipeline context}
\label{sec:context}

Every step (built-in or custom) is a two-argument callable
\texttt{f(context, step\_config)}. The second argument is the step's YAML mapping with the \texttt{name} key removed. The first is a \texttt{PipelineContext}, which wraps the data shared by all steps and exposes the services they have in common. It acts as the shared state of the pipeline. A step may mutate the context in place and return nothing, return a dictionary (which replaces the data held by the context, while its services are kept) or return a context, which replaces the current one. All 25 built-in steps mutate in place and return the context.

\subsubsection{Default context entries}
\label{sec:context:keys}

Before the first step runs, MEEGFlow creates a context for the recording and fills it with six entries. Four hold the recording's metadata as returned by the reader: \texttt{subject}, \texttt{task}, \texttt{session} and \texttt{acquisition}, each set to \texttt{None} when the dataset does not use that entity. The run entity is used to find recordings but is not copied into the context. \texttt{preprocessing\_steps} is an empty list to which steps append a record of what they did, and from which the reports are later built. Finally, \texttt{all\_raw} is a list of preloaded \texttt{mne.io.Raw} objects, one per file of the recording (for example, the run files of a BIDS recording with several runs).

No other entry exists at the start. In particular, there is no \texttt{raw} entry. Most steps work on a single continuous recording, and the pipeline has to create it, normally by making \texttt{concatenate\_recordings} its first step. Steps that accept a list of recordings, such as \texttt{strip\_recording} with \texttt{instance: all\_raw}, can run before that. A step that needs a missing entry stops with an error naming that entry, and the recording is reported as failed (Section~\ref{sec:flow}).

Custom steps and \texttt{call\_module} can store arbitrary Python objects under user-defined names, which can then be accessed by subsequent built-in or custom steps. Context entry names are therefore conventions rather than reserved variables. This allows a pipeline to maintain multiple intermediate representations of the same recording, rather than enforcing a single linear sequence of transformations. Twelve of the 25 built-in steps take an \texttt{instance} parameter specifying the context entry on which they operate, so the same operation can be applied to \texttt{raw}, to \texttt{epochs}, or to any other existing object of the correct type in the context. For example, a pipeline can retain an unfiltered copy of a recording while processing a second version, and subsequently compare both representations in the HTML report. The \texttt{PipelineContext} therefore provides a flexible shared state through which more complex, branching, or comparative processing workflows can be expressed within the same pipeline.

\subsection{Outputs and provenance reports}
\label{sec:reports}

Outputs are written under the derivatives root (an explicit output root if one was given, otherwise \texttt{derivatives/meegflow} inside the dataset), using BIDS-style paths built from the recording's entities. Reports are written to the recording's datatype folder (\texttt{eeg} or \texttt{meg}), and the continuous recording saved from the \texttt{raw} entry takes the datatype as its suffix (\texttt{\_eeg.fif}, \texttt{\_meg.fif}).

\texttt{save\_clean\_instance} writes a named instance as \texttt{fif}, \texttt{pickle}, \texttt{hdf5} or \texttt{numpy}, defaulting to \texttt{fif} for MNE \texttt{Raw} and \texttt{Epochs} objects and to \texttt{pickle} for anything else. An instance named other than \texttt{raw} or \texttt{epochs} needs an explicit \texttt{suffix}.

The formats differ in what survives the write. \texttt{fif} calls the object's own \texttt{save} method and \texttt{pickle} serializes the whole Python object, so both preserve the measurement information and read back as the object that was written. For \texttt{Epochs}, the HDF5 writer calls MNE's \texttt{save}, which writes a FIF file under an \texttt{.h5} name; for a continuous recording or any other object, it writes a single array dataset with no channel names, sampling frequency or measurement information. The NumPy writer saves the data array alone in every case.

Both reports are rendered from \texttt{preprocessing\_steps}, the list to which the steps append their records as the pipeline runs (Section~\ref{sec:context:keys}). \texttt{generate\_json\_report} writes the recording's entities, the ordered step list with each step's parameters and recorded diagnostics, and (when a continuous instance is present) its channel count, sampling frequency and sample count, encoded so that NumPy scalars and arrays survive serialization.
The JSON report contains no aggregated information: quantities such as the final total number of bad channels or the proportion of epochs retained are derivable from the step records but are not precomputed.

\texttt{generate\_html\_report} builds an MNE \texttt{Report} containing, when available, a map of the channels flagged by the detection steps, one panel per channel type that has any (EEG electrodes, magnetometers and gradiometers), a collapsible table rendering every provenance record, ICA component topographies with the electrooculography (EOG) and electrocardiography (ECG) detection scores, before/after contrast panels for any pair of named instances, and the usual continuous, event, epoch and evoked figures.

\subsection{Interfaces}
\label{sec:interfaces}

MEEGFlow provides two complementary interfaces for executing its processing pipelines: a command-line interface for standalone and batch execution, and a Python API for programmatic integration into existing workflows.

The \texttt{meegflow} command provides a single entry point for configuring and executing a pipeline. It takes the pipeline configuration file, the dataset and output roots, the reader and its required parameters, and a set of filters that specify which recordings should be processed. These filters can be used to select recordings according to their BIDS entities, such as subject, session, task, or run, while additional options specify the input file extension and I/O backend. After execution, MEEGFlow reports the processing status of each recording and writes a \texttt{pipeline\_results.json} file containing the outcome of the processed recordings.

For users requiring tighter integration with their own analysis pipelines, MEEGFlow exposes the same functionality through a Python API. The API allows pipelines to be constructed and executed directly from Python, making it possible to incorporate MEEGFlow into larger applications, automated workflows, or custom processing environments. It is also the interface for extending the framework with user-defined reader classes, whereas the command-line interface is limited to the two readers distributed with MEEGFlow.

\section{Built-in Preprocessing Steps}
\label{sec:steps}

MEEGFlow provides a collection of built-in preprocessing steps covering common M/EEG preprocessing operations (Table~\ref{tab:steps}). These steps are not intended to introduce new signal-processing algorithms, but rather to expose established preprocessing operations within MEEGFlow's configuration-driven execution model. Most built-in operations delegate their numerical computation to established libraries, in particular MNE-Python. All steps share the same configuration, execution and context mechanisms, and all except the three output steps append a provenance record, so steps can be combined, reordered, or repeated within a pipeline while the processing history stays consistent.

Five steps are specific to MEG and wrap the standard MNE-Python implementations. \texttt{maxwell\_filter} applies Maxwell filtering by signal-space separation (SSS) \citep{Taulu2005} or, with \texttt{st\_duration}, its temporal extension (tSSS) \citep{Taulu2006}, optionally with fine-calibration and cross-talk correction (given the site's files) and, given head positions, movement compensation. \texttt{find\_bads\_maxwell} uses the same model to detect noisy and flat MEG channels. \texttt{compute\_head\_pos} estimates, from continuous head-position-indicator (cHPI) coils, the head positions used for movement compensation. \texttt{compute\_ssp} computes signal-space projectors \citep{Uusitalo1997} for cardiac or ocular artifacts, and \texttt{apply\_gradient\_compensation} sets the synthetic-gradiometer compensation of CTF systems. For \texttt{maxwell\_filter}, \texttt{find\_bads\_maxwell} and \texttt{compute\_ssp}, every keyword argument of the underlying MNE function can be given in the step and is passed through unchanged, so any argument left out takes MNE's default. \texttt{compute\_head\_pos} exposes the main parameters of MNE's cHPI functions, with MNE's defaults, and \texttt{apply\_gradient\_compensation} takes the compensation grade (default 3).

\texttt{find\_flat\_channels} handles each channel type separately, since magnetometers and gradiometers are measured in different units (T and T/m): it uses a variance threshold per channel type, equivalent to a standard deviation of 1~fT for magnetometers and MEG reference channels, 1~fT/cm for gradiometers and 1~$\mu$V for every other type.

The available operations are not restricted to the built-in steps listed in Table~\ref{tab:steps}. MEEGFlow provides the \texttt{call\_module} step, which allows arbitrary Python functions or methods from libraries available in the execution environment to be invoked as pipeline steps. Arguments can reference objects stored in the context by prefixing their names with \texttt{data\_\_}, and returned objects can subsequently be stored back into the context for use by later steps. This provides direct access to the broader Python scientific ecosystem without requiring each external operation to be implemented as a dedicated MEEGFlow step. In particular, it allows users to invoke any function provided by the installed version of MNE-Python, including operations that are not explicitly wrapped as built-in MEEGFlow steps. Consequently, MEEGFlow separates the definition of the workflow from the implementation of individual preprocessing operations: the library provides the execution, configuration, and provenance framework, while the underlying computational operations can be supplied by MEEGFlow itself or by external Python packages.

\begin{table}[htbp]
\caption{The 25 built-in steps of MEEGFlow, grouped by defining module.
  $^{\dagger}$At the version described here, \texttt{reference} re-references a
  copy of the instance and leaves the instance itself unchanged, although it
  adds the operation to the provenance record.}
\label{tab:steps}
\centering
\small
\begin{tabular}{lll}
\toprule
\textbf{Module} & \textbf{Step name} & \textbf{Description} \\
\midrule
\multirow{4}{*}{Recording}
  & \texttt{strip\_recording}        & Crop to the first--last event window plus padding \\
  & \texttt{concatenate\_recordings} & Join the files of a recording into \texttt{raw} \\
  & \texttt{copy\_instance}          & Copy a named instance under a new name \\
  & \texttt{call\_module}            & Call any importable callable or object method \\
\midrule
\multirow{4}{*}{Channels}
  & \texttt{set\_montage}               & Assign a standard electrode montage \\
  & \texttt{drop\_unused\_channels}     & Remove named channels \\
  & \texttt{interpolate\_bad\_channels} & Interpolate bad channels (spherical splines for EEG) \\
  & \texttt{drop\_bad\_channels}        & Remove bad channels without interpolation \\
\midrule
\multirow{2}{*}{Filtering}
  & \texttt{bandpass\_filter} & Apply Butterworth IIR high- and low-pass filters \\
  & \texttt{notch\_filter}    & Remove line noise at named frequencies \\
\midrule
\multirow{2}{*}{Transforms}
  & \texttt{resample}  & Change the sampling frequency, optionally rescaling events \\
  & \texttt{reference} & Re-reference EEG to the average or named channels$^{\dagger}$ \\
\midrule
ICA
  & \texttt{ica} & Fit ICA and remove EOG/ECG-detected or selected components \\
\midrule
\multirow{5}{*}{MEG}
  & \texttt{maxwell\_filter}               & Apply SSS or tSSS, optionally with movement compensation \\
  & \texttt{find\_bads\_maxwell}           & Flag noisy and flat MEG channels \\
  & \texttt{compute\_head\_pos}            & Estimate head position from cHPI coils \\
  & \texttt{compute\_ssp}                  & Add ECG or EOG signal-space projectors \\
  & \texttt{apply\_gradient\_compensation} & Set the CTF gradient compensation grade \\
\midrule
Bad detection
  & \texttt{find\_flat\_channels} & Flag channels with variance below a per-type threshold \\
\midrule
\multirow{3}{*}{Epoching}
  & \texttt{find\_events}     & Extract events from annotations or a stim channel \\
  & \texttt{epoch}            & Cut epochs around events \\
  & \texttt{chunk\_in\_epoch} & Cut fixed-length epochs \\
\midrule
\multirow{3}{*}{Output}
  & \texttt{save\_clean\_instance}  & Write an instance in one of four formats \\
  & \texttt{generate\_json\_report} & Write a machine-readable JSON report \\
  & \texttt{generate\_html\_report} & Write an interactive MNE HTML report \\
\bottomrule
\end{tabular}
\end{table}

\section{Conclusion}
\label{sec:conclusion}

MEEGFlow provides a configuration-driven framework for defining, executing, extending, and documenting M/EEG preprocessing workflows. Its architecture separates the scientific specification of the workflow from data discovery, the implementation of individual processing operations, execution infrastructure, and provenance recording. The processing sequence itself is represented as a portable YAML document that specifies which steps are executed, in which order, and with which parameters. Because this document is plain text and independent of the recordings selected for processing, it can be version-controlled, shared alongside a publication or dataset, and reused across datasets without modifying the pipeline code.

The same workflow can be applied to BIDS-organized datasets or to legacy directory structures, while the \texttt{datatype} configuration adapts built-in defaults to EEG or MEG processing. MEEGFlow does not aim to reimplement the broader M/EEG signal-processing ecosystem: built-in steps expose common operations, while \texttt{call\_module} allows functions from installed Python packages to be invoked directly from the pipeline and custom steps can be added as ordinary Python functions without modifying the library itself. Execution is similarly separated from the scientific workflow, allowing the same pipeline definition to be run sequentially, in parallel on a workstation, or through the supported distributed-execution backends by modifying only the \texttt{execution} configuration.

By bringing workflow specification, heterogeneous data discovery, extensibility, execution, and structured provenance within the same framework, MEEGFlow is intended to reduce the amount of orchestration code required to construct and reproduce M/EEG preprocessing pipelines while preserving the flexibility needed to adapt them to different datasets and analysis requirements.

\section*{Data and Software Availability}

MEEGFlow is available at \url{https://github.com/Picnic-DoC/meegflow}, and release \texttt{v0.1.20} is distributed on PyPI as \texttt{meegflow}. MEEGFlow is released under the BSD-3-Clause license. The version described in this paper is commit \texttt{3c8bbf5a5f4cf932f01f5874653e79a95f9691cf}.

No new data were generated for this paper.

\section*{Author Contributions}

\textbf{Laouen Belloli:} \textit{Conceptualization, Software development, Software evaluation and testing, Writing -- original draft, Writing -- revision}.
\textbf{Kenza Bennis:} \textit{Conceptualization, Software evaluation and testing, Writing -- revision}.
\textbf{Giovanni Marraffini:} \textit{Software evaluation and testing, Writing -- revision}.
\textbf{Trinidad Borrell:} \textit{Software evaluation and testing, Writing -- revision}.
\textbf{Diego Fernandez Slezak:} \textit{Supervision, Writing -- revision}.
\textbf{Jacobo Sitt:} \textit{Conceptualization, Supervision, Writing -- revision}.

\section*{Conflict of Interest}

The authors declare no conflicts of interest.

\bibliographystyle{abbrvnat}
\bibliography{references}

\end{document}